\documentclass[runningheads]{llncs}

\usepackage{amsmath,amsfonts}
\usepackage{graphicx}
\usepackage{booktabs}
\usepackage{tikz}
\usetikzlibrary{positioning, arrows.meta, shapes.geometric, fit, calc}
\usepackage{algorithm}
\usepackage{algorithmic}
\usepackage{float}
\usepackage{xcolor}
\usepackage[hidelinks]{hyperref}
\definecolor{sigGreen}{HTML}{0E7C2E}
\newcommand{\sig}[1]{\textcolor{sigGreen}{\textbf{#1}}}

\begin{document}

\title{Where Taste Meets Intent:  Relevance-Gated Personalization for Apple Music Search\thanks{Accepted at the Industry Day of the European Conference on Information Retrieval (ECIR 2027), Southampton, UK, to appear in the proceedings (LNCS, Springer). This preprint is the version submitted prior to acceptance.}}
\titlerunning{Where Taste Meets Intent}
 
\author{%
Vishalaksh Aggarwal\thanks{These authors contributed equally to this work.} \and
Suriya Venkatesan$^{\star\star}$ \and
Jagan Varadarajan \and
Nick Tucey \and
Santosh Shankar%
}
\authorrunning{V. Aggarwal et al.}

\institute{%
Apple\\
\email{\{vishalaksh,suriya\_venkatesan,jagan\_varadarajan,}\\
\email{ntucey,santosh\_shankar\}@apple.com}%
}

\maketitle

\begin{abstract}
Music search queries are often ambiguous: “red” could be a song, an album, or an artist, depending on the user’s intent. We present a relevance-gated personalization mechanism for Apple Music search. A lightweight user embedding, mean-pooled from the item embeddings in each user's history, requires no separate user tower or additional training. A relevance-gated score combines user features with the base ranker and prevents filter bubbles. The personalization term pairs a discovery signal (taste similarity) with a historical-match signal (play-count affinity), and the mechanism degrades gracefully when no history is available. Online A/B testing on the US storefront yields $+0.26\%$ overall conversion and $+0.56\%$ on affected sessions\footnote{Affected sessions are treatment sessions in which personalization altered the result set relative to the counterfactual non-personalized results.}, and the mechanism now runs worldwide.

\end{abstract}

\usetikzlibrary{arrows.meta}

\newcommand{\songrow}[7][]{%
  \node[#2] at (#3,#4) {};
  \node[anchor=west, align=left, inner sep=0pt, font=\sffamily\footnotesize]
    at ({#3+0.25},{#4-0.4}) {#5\\[-2pt]{\scriptsize\color{black!50}#6}};
  \node[tag, #1] at ({#3+3.65},{#4-0.4}) {#7};}
\newcommand{\searchbar}[1]{%
  \node[bar] at (#1,0) {};
  \draw[black!55, line width=0.6pt] ({#1+0.3},-0.35) circle (0.1)
       ({#1+0.37},-0.42) -- ({#1+0.47},-0.52);
  \node[anchor=west, font=\sffamily\small] at ({#1+0.6},-0.35) {rock hits};}

\section{Introduction}
\label{sec:introduction}

\begin{figure}[!t]
\centering
\resizebox{\linewidth}{!}{%
\begin{tikzpicture}[
  font=\footnotesize,
  accent/.style={draw=orange!75!black},
  row/.style={draw=black!18, rounded corners=2pt, minimum width=4cm,
              minimum height=0.8cm, anchor=north west, inner sep=0pt},
  hit/.style={row, accent, fill=orange!12, line width=0.8pt},
  bar/.style={draw, line width=0.7pt, rounded corners=3pt, minimum width=4cm,
              minimum height=0.7cm, anchor=north west, inner sep=0pt},
  tag/.style={draw, circle, inner sep=0pt, minimum size=0.4cm, font=\scriptsize},
  zone/.style={draw, rounded corners=3pt, minimum width=3.1cm, minimum height=1.8cm,
               text width=2.85cm, align=center, anchor=north west, line width=0.6pt},
  axis/.style={line width=0.9pt, -{Stealth[length=2.2mm]}},
]
\searchbar{0}
\songrow[accent, text=orange!75!black]{hit}{0}{-0.9}
  {\textbf{\color{orange!50!black}Kesariya}}{Pritam, Arijit Singh}{ii}
\songrow{row}{0}{-1.7}{Bohemian Rhapsody}{Queen}{iii}
\songrow{row}{0}{-2.5}{Enter Sandman}{Metallica}{i}
\songrow{row}{0}{-3.3}{Back In Black}{AC/DC}{i}
\songrow{row}{0}{-4.1}{Sweet Child O' Mine}{Guns N' Roses}{i}
\node[font=\rmfamily\small] at (2.0,-6.2) {(a) Ungated personalization};

\begin{scope}[xshift=0.25cm]
\draw[axis] (5.5,-4.9) -- (12.3,-4.9);
\draw[axis] (5.5,-4.9) -- (5.5,-0.75);
\node[zone, accent, fill=orange!12, line width=0.9pt] at (5.6,-1.0)
  {(ii) \textit{suppress}\\ filter-bubble guard};
\node[zone, line width=1.4pt] at (8.8,-1.0) {(iii) \textit{blend}\\ primary value zone};
\node[zone] at (5.6,-2.9) {(iv) \textit{inert}\\ no signal applies};
\node[zone] at (8.8,-2.9) {(i) \textit{pass-through}\\ relevance carries};
\node[anchor=north, font=\scriptsize] at (7.15,-5.05) {low};
\node[anchor=north, font=\scriptsize] at (10.35,-5.05) {high};
\node[anchor=east, font=\scriptsize] at (5.35,-1.9) {high};
\node[anchor=east, font=\scriptsize] at (5.35,-3.8) {low};
\node[anchor=north, font=\bfseries\footnotesize] at (8.75,-5.4) {Query--item relevance};
\node[anchor=south, rotate=90, font=\bfseries\footnotesize] at (4.65,-2.85) {Item--user affinity};
\node[font=\rmfamily\small] at (8.75,-6.2) {(b) Policy zones};
\end{scope}

\draw[accent, line width=0.8pt, dashed, -{Stealth[length=2mm]}]
  (4.05,-1.3) .. controls (5.2,-1.3) and (5.3,0.1) .. (6.65,0.1)
              .. controls (7.25,0.1) and (7.4,-0.4) .. (7.4,-0.95);

\searchbar{13.1}
\songrow{row}{13.1}{-0.9}{Bohemian Rhapsody}{Queen}{iii}
\songrow{row}{13.1}{-1.7}{Enter Sandman}{Metallica}{i}
\songrow{row}{13.1}{-2.5}{Back In Black}{AC/DC}{i}
\songrow{row}{13.1}{-3.3}{Sweet Child O' Mine}{Guns N' Roses}{i}
\songrow{row}{13.1}{-4.1}{Seven Nation Army}{The White Stripes}{i}
\node[font=\rmfamily\small] at (15.1,-6.2) {(c) Relevance-gated (ours)};
\end{tikzpicture}%
}

\caption{Relevance-gated personalization at a glance. (a)~For \texttt{rock hits},
ungated personalization ranks \emph{Kesariya} (a popular Bollywood ballad) first: the user prefers it, but it does
not match the query. (b)~The four policy zones of Eq. \ref{eq:gate}, by query--item relevance
and item--user affinity: (i)~\textit{pass-through} (high relevance, low affinity):
relevance carries; (ii)~\textit{suppress} (low relevance, high affinity): the
filter-bubble guard, where \emph{Kesariya} lands; (iii)~\textit{blend} (both high):
the primary value zone; (iv)~\textit{inert} (both low): no signal applies.
(c)~With gating, affinity reorders only relevant items: \emph{Bohemian Rhapsody}
rises to the top and \emph{Kesariya} is suppressed. Circled tags give each result's zone.}
\label{fig:zones}
\end{figure}
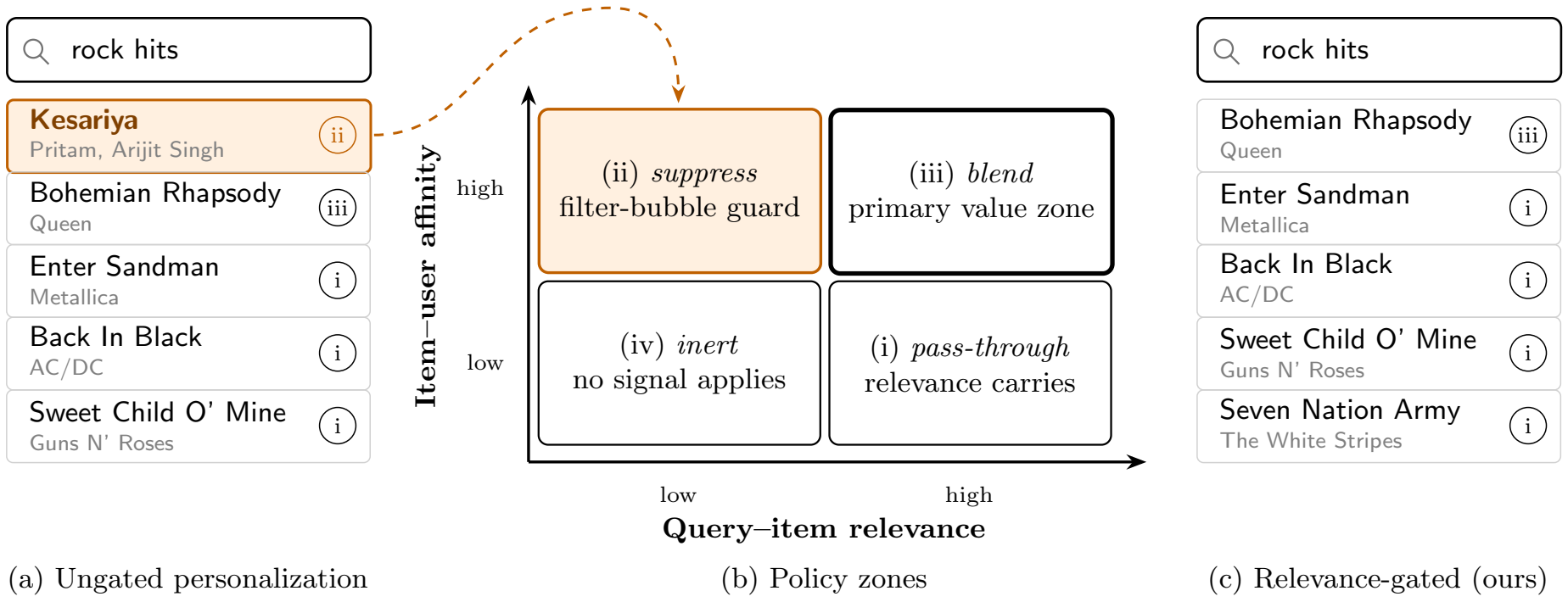

The search bar is a primary entry point for content discovery in streaming platforms. Unlike web search, music queries are frequently ambiguous and multi-intent, so a query such as ``red'' might refer to Taylor Swift's album, to the artist ``girl in red,'' or to songs that simply contain ``red'' in the title, and which interpretation is correct depends on the user. Traditional inverted-index search handles navigational queries well, but it cannot capture the relationship between a user's taste and the results they expect. Personalizing music search is challenging for several reasons. First, queries are short and ambiguous, so the query alone rarely pins down a single intent. Second, the result set is heterogeneous because it spans multiple entity types such as songs, albums, playlists, and artist pages, and the right entity type depends on what the user actually wants. Third, new users and new releases have little or no interaction data, so individual-level personalization signals are weak in the cold-start regime; only coarser cohort-level signals (e.g., storefront) remain available. Fourth, over-personalization risks filter bubbles, where a user's history can override genuine query intent (Fig.~\ref{fig:zones}). Finally, the system must serve every request within a tight P95 budget, so any personalization layer must add only modest latency.

\textbf{Contributions.} We make three contributions. First, we introduce a relevance-gated scoring rule (Eq.~\ref{eq:final_score}) in which a composite gate $\gamma$ confines personalization to query-relevant items, so the rule structurally prevents filter bubbles. Second, we propose a dual-signal personalization term (discovery and historical match) built on a mean-pooled user embedding, requiring no user tower or user-specific parameters. Third, we report production A/B evidence from a US-storefront deployment: $+0.26\%$ overall conversion and $+0.56\%$ on affected sessions.

\textbf{Related work.} The closest prior work is DPSR~\cite{zhang2020towards}, which is a two-tower model that encodes user behavior \emph{within} the query tower. We instead personalize at inference time using item embeddings, so training requires no per-user data, and personalization enters as a separate additive term on top of the base ranker's score. Dedicated user towers~\cite{covington2016deep} learn rich representations, but they do so at the cost of training and serving complexity, whereas our mean-pooled embedding is a lightweight functional alternative. Our embedding follows dense bi-encoder retrieval~\cite{karpukhin2020dense,reimers2019sentence}, and the personalization layer is complementary to any learning-to-rank approach~\cite{burges2005learning}.

\section{Methodology}
\label{sec:methodology}

Given a query $q$ from user $u$ and candidates $i\in\mathcal{R}$ with base scores $s_{\text{rank}}(q,i)$, we re-rank using $u$'s listening history $\mathcal{H}_u$ \emph{without} degrading precision, combining an embedding model with a relevance-gated scoring rule (Eq.~\ref{eq:final_score}).

\textbf{Embedding model.} A bi-encoder with query and item towers projects both into a shared 128-d cosine space. The model aggregates songs co-played for a query across result lists, albums, and playlists. Songs are the atomic units; album, playlist, and artist embeddings are precomputed via mean pooling over constituent song embeddings. The item tower fuses three modalities: per-field text (e.g., title, artist, genre), each encoded by a frozen, internally pretrained BERT~\cite{devlin2019bert}; audio timbre features; and statistical signals (e.g., popularity, document age and time decay). Only the projection and fusion head is trained; freezing BERT lets us cache field embeddings and host the small head cheaply. Positives are anonymized query-document pairs, and negatives mix the search-log distribution and the catalog, since catalog-only (uniform) negatives rarely contain popular items and would bias the model toward popularity~\cite{zhang2020towards}. The model is trained with a pairwise hinge loss.

\textbf{Zones of personalization.} Personalization can only \emph{enhance} query intent, and it must never override it. Plotting query--item relevance against item--user affinity yields four zones (Fig.~\ref{fig:zones}): the suppress zone (high affinity, low relevance) is the filter-bubble guard, and the blend zone (both high) is where personalization helps most. 

\textbf{User embedding.} Given user $u$'s listening history $\mathcal{H}_u$, capped at a maximum number of items drawn from a recent time window, we define the user embedding $\mathbf{z}_u$ as the mean of the pre-computed item embeddings in $\mathcal{H}_u$.

\textbf{Relevance-gated scoring.} We score each candidate as
\begin{equation}
s_{\mathrm{final}}(q,i,u) = s_{\mathrm{rank}}(q,i) + \gamma(q,i)\cdot s_{\mathrm{pers}}(u,i),
\label{eq:final_score}
\end{equation}

The gate reuses two base-ranker signals, the text-match score $t$ (lexical query--field
overlap from the inverted index) and the popularity score $\rho$, as a piecewise composite:

\begin{equation}
\gamma(q,i)=
\begin{cases}
1, & t \ge \tau_\ell,\\
\rho\cdot t, & \tau_0 \le t < \tau_\ell,\ \rho \ge \rho_0,\\
\epsilon, & \tau_0 \le t < \tau_\ell,\ \rho < \rho_0,\\
0, & t < \tau_0,
\end{cases}
\label{eq:gate}
\end{equation}
where $\tau_\ell$ and $\tau_0<\tau_\ell$ are the strong-match and relevance-floor thresholds, $\rho_0$ is a popularity threshold, and $\epsilon$ is a small constant; personalization thus passes fully on strong matches, is scaled by popularity or down-weighted on moderate ones, and is zeroed below $\tau_0$ (the filter-bubble guard).

The multiplicative coupling imposes a relevance floor: under an additive alternative
$s_{\mathrm{rank}}+s_{\mathrm{pers}}$, a user with heavy Indian-music history searching
``rock hits'' could see Indian ballads promoted (Fig.~\ref{fig:zones}a), since $s_{\mathrm{pers}}$ alone would
override low relevance. With gating, $\gamma\approx0$ for those items and such failures
are averted (Fig.~\ref{fig:zones}c).

\textbf{Discovery and historical match.} The personalization term decomposes into two complementary signals:
\begin{equation}
    s_{\text{pers}}(u, i) = \underbrace{\alpha_f\, 2^{\beta_f\, c}}_{\text{discovery } f(c)} + \underbrace{s_{\text{rank}}\!\left(\tfrac{\beta_g}{1+e^{\beta_g - n}}\right)}_{\text{historical match } g(n)}
    \label{eq:pers_score}
\end{equation}

Here $c=\mathrm{sim}(\mathbf{z}_u,\mathbf{z}_i)$ is taste similarity and $n=\mathrm{playcount}(u,i)$. The discovery term $f$ (with $f=0$ for $c\le0$) grows exponentially with $c$ and is independent of play count, so it surfaces fresh items that match the user's taste. The historical-match term $g$ scales the base rank by a sigmoid in $n$ that starts small, rises with repeated plays, and saturates, capping $g$ at $\beta_g\,s_{\text{rank}}$, so no single track dominates. Since $g(0)>0$, items the user has not yet played still receive a mild boost proportional to $s_{\text{rank}}$ when they pass the gate, acting as an extra relevance signal. All hyperparameters ($\tau_0$, $\tau_\ell$, $\rho_0$, $\epsilon$, $\alpha_f$, $\beta_f$, $\beta_g$) are tuned on held-out search logs.

\textbf{Cold start, safeguards, serving.} When history is missing, the system gracefully falls back to cohort-level personalization (e.g., storefront). When history is sparse, the system relies on embedding similarity to up-rank items, enabling the feedback loop to quickly acquire signal while gating prevents low-confidence personalization from affecting ranking. Personalization runs in two stages: a lightweight linear boost over the full candidate pool for recall, then the gated rule of Eq.~\ref{eq:final_score} on the merged shortlist, adding ${\sim}20$~ms to end-to-end P95 latency.
\section{Results and Discussion}
\label{sec:results}

\leavevmode\hspace*{\parindent}\textbf{Protocol.} We conducted a 14-day online A/B test on the US storefront with three 20\% traffic arms, using different personalization settings, measuring conversion and tap position overall and on affected sessions.

\textbf{Online A/B.} On the winning arm, conversion improved by \sig{$+0.259\%$} overall and by \sig{$+0.565\%$} on affected sessions. Average tap position fell by \sig{$-0.606\%$} overall and by \sig{$-1.60\%$} on affected sessions, which means users reached their target earlier (all results are statistically significant at $\alpha{=}0.05$ under a two-sided $t$-test). The treatment subsequently launched to 100\% of US storefront traffic, and it now runs worldwide. When we break the lift down by query source, user-typed queries see roughly $3{\times}$ the affected-session lift of typeahead-completed queries (\sig{$+1.08\%$} versus \sig{$+0.346\%$}), which is consistent with personalization helping most where intent is most ambiguous.

\textbf{Why heuristics over a learned ranker.} Gating makes personalization \emph{amplify} rather than replace relevance by zeroing out low-match items, preventing taste from overriding intent. Encoding $\gamma$ as a fixed composite of base-ranker signals enforces this structurally, keeps personalization a separable additive term, degrades gracefully under cold start, and makes each term's contribution interpretable.
\section{Conclusion}
\label{sec:conclusion}
Relevance gating confines personalization to query-relevant items, preventing taste from overriding query intent while adding only ${\sim}20$~ms to end-to-end P95 latency; the mechanism now runs worldwide. Future work will explore user clustering for diverse tastes and richer history signals.

\section*{Acknowledgments}
{\small
The authors thank Sean Suchter, Lauren Hauser, Sam Harami, and Mona Jain
for their contributions. Generative AI tools were used only for limited
language polishing; all technical content, results, and final manuscript
decisions were produced and verified by the authors.\par}

\bibliographystyle{splncs04}
\bibliography{references}

\end{document}